\documentclass{aa}
\usepackage{graphicx}
\usepackage{txfonts}
\usepackage{gensymb}
\usepackage{amsmath}
\usepackage{placeins}
\usepackage{hyperref}
\hypersetup{colorlinks,linkcolor={black},citecolor={blue},urlcolor={blue}}
\graphicspath{{./}{figures/}{derived/}}

\providecommand{\ion}{}\renewcommand{\ion}[2]{#1\,\textsc{\romannumeral #2}}   
\newcommand{\nodata}{\ldots}
\newcommand{\facilities}[1]{\medskip\noindent\textit{Facilities:} #1\par}
\newcommand{\software}[1]{\noindent\textit{Software:} #1\par}

\begin{document}

\title{Deep Optical Images of Three New Galactic Nebulae: Two Evolved PNe and an Ionized Nebula Around a DO Star}

\author{Yann Sainty\inst{1}
        \and Julien De Winter\inst{2}
        \and Justin Anderson\inst{3}
        \and Zouhair Benkhaldoun\inst{4}
        \and Robert A.\ Fesen\inst{5}}
\institute{Sainty Astronomy, 67370 Berstett, France\\
           \email{contact@yann-sainty.com}
           \and University of Mons, 20 Place du Parc, B-7000 Mons, Belgium
           \and MDM Observatory, Kitt Peak National Observatory,
                950 N. Cherry Ave., Tucson, AZ 85719, USA
           \and Oukaimeden Observatory, High Energy Physics and
                Astrophysics Lab, Faculty of Sciences Semlalia, Cadi Ayyad
                University, Marrakech, Morocco
           \and 6127 Wilder Lab, Department of Physics and Astronomy,
                Dartmouth College, Hanover, NH 03755 USA}

\titlerunning{Three New Galactic Nebulae}
\authorrunning{Sainty et al.}
\date{}

\abstract
{Deep wide-field narrowband surveys are revealing numerous large,
extremely faint emission nebulae around hot evolved stars. Deciding
whether such objects are bona fide evolved planetary nebulae (PNe) or
photoionized ambient interstellar gas is a recurring classification
problem that must be addressed case by case.}
{We present the first dedicated study of three large nebulae first
reported in the Northern Sky Narrowband Survey (NSNS), located in
Perseus, Cepheus, and Draco, with the aim of establishing their nature
and characterizing their ionizing stars.}
{We obtained very deep H$\alpha$ and [\ion{O}{3}] images of the three
fields (up to 100~hr of integration per field), measured each nebula in
the NSNS DR0.2 [\ion{O}{3}] and H$\alpha$ data, and
analyzed the central stars using Gaia astrometry and photometry (DR3
and DR4), Johnson $UBV$ photometry,
GALEX ultraviolet photometry, and blackbody fits to their spectral
energy distributions.}
{The Perseus nebula is a 6$'$ [\ion{O}{3}]-dominated nebula centered on
an 81~kK white dwarf at $\approx$630~pc, implying a 1.1~pc diameter and
a kinematic age of $\sim$22~kyr. The Cepheus nebula is a 10$'$ high-excitation nebula
centered on a UV-bright compact star ($T_{\rm eff} \gtrsim 60$~kK,
$R \approx 0.02$--0.035~R$_{\odot}$) at $\approx$1~kpc, implying a
$\sim$3~pc diameter at the upper end of the known PN size
distribution. Both are therefore apparent evolved PNe.
In contrast, the Draco nebula, a 22$'$ [\ion{O}{3}] nebula around the luminous DO star HS~1830+7209 at $3.8$~kpc, would be $\sim$24~pc
across, excluding a PN at high confidence if this star is the ionizing source. It is probably ambient halo
gas photoionized in situ by the DO star, a smaller analog of the
ionized nebulosity around PG~1034+001.}
{Deep imaging combined with Gaia astrometry can classify such nebulae
even before spectroscopy. Two of the three objects are apparent evolved
PNe awaiting spectroscopic confirmation, while the third is probably a rare example of interstellar gas ionized in situ by a hot evolved star.}


\maketitle

\section{Introduction}

Highly evolved planetary nebulae (PNe) and their mimics form an
observationally challenging class of objects. They are angularly large, of very
low surface brightness, and often strongly shaped by their interaction
with the interstellar medium (ISM) \citep{Tweedy1996, Frew2010}.
A true PN is the ionized remnant of the material ejected by a low- or
intermediate-mass star at the end of its asymptotic giant branch
evolution, photoionized by the hot remnant core. No single observable
establishes this nature. Modern classification schemes rely on a
combination of criteria, including a hot, subluminous central
star, an ionization structure and emission-line
ratios typical of photoionization by a hot compact source, a physical
size within the range reached by PNe before dissipating into the ISM
($\lesssim$3~pc), and, ultimately, the detection of expansion at
20--60~km~s$^{-1}$, which separates ejected shells from static ambient
gas \citep{Frew2010, Parker2022}. The principal contaminants of PN
catalogs are H~II regions, supernova remnants (SNRs), and, most
insidiously, Str\"omgren zones carved into the ambient ISM by hot
evolved stars, which can closely mimic the morphology and excitation
of a genuine evolved PN \citep{Frew2010}.

The archetype of this ambiguity is Abell~35, whose bright central
object is the rapidly rotating cool star BD$-$22$\degree$3467 paired
with a hot DAO white dwarf companion ($T_{\rm eff} = 80\pm3$~kK;
\citealt{Jacoby1981, Herald2002}). The nebula, long catalogued as a
PN, is now generally regarded as photoionized ambient ISM shaped by
the system's supersonic motion \citep{Hollis1996, Frew2010}.
On larger scales, hot white dwarfs and pre-white dwarfs moving through
the ISM can ionize parsec-scale volumes of ambient gas, as
demonstrated by the degrees-wide ionized nebulosity associated with
PG~1034+001 \citep{Hewett2003, Rauch2004}, itself first announced as
the largest known PN before being reinterpreted. Conversely, genuine
PNe around hot sdO/pre-white dwarf stars are well documented, HFG~1
around the pre-cataclysmic binary V664~Cas being a classic example
\citep{Heckathorn1982, HeckathornFesen1985, Boumis2009}.

The Northern Sky Narrowband Survey (NSNS; \citealt{Ziegenbalg2025}),
an ultra-deep amateur H$\alpha$/[\ion{O}{3}]/[\ion{S}{2}] survey of
the northern sky, is proving to be a rich source of such large, faint
nebulae. Its author maintains a list of uncataloged extended objects
found in the survey data\footnote{\url{https://www.simg.de/catalog/}. Entry
O100.8 was removed from the list on 2026 December 19, once the object was
registered.},
several of which are [\ion{O}{3}]-emitting regions for which the
list also identifies a hot white dwarf near the geometric center. In the course of a systematic
cross-match of NSNS extended [\ion{O}{3}] emission against Gaia-based
catalogs of hot white dwarfs \citep{GentileFusillo2021} and hot
subdwarfs \citep{Culpan2022}, we independently recovered three of
these objects, first reported in that list as entries O159.1
(in Perseus), O100.8 (in Cepheus), and O102.9 (in Draco), none of
which appears as a nebula in the HASH PN database \citep{Parker2016}, in SIMBAD,
or in any nebular catalog known to us. HASH only has an entry at the position of
the star HS~1830+7209 (HASH ID 22462), a 1$'$ candidate with a diameter noted as
questionable, which does not describe the 22$'$ nebula. Following the discoverer-syllable
naming conventions of the amateur PN registry, the Cepheus nebula
has been registered as ZieSaiDW~1 and the Perseus
nebula as Sai~4. The
related designation ZieSaiDW~2 refers to the large nebula near
$\gamma$~Aql presented in a companion paper \citep{Sainty2026}. The
Draco object is probably not a PN (\S3.3) and the registry convention does not
apply to it, so we refer to it as the HS~1830+7209 nebula, after its
central star, following the usage for its analogs. Dedicated professional
follow-up of nebulae first noticed by amateur surveys and imagers is
proving productive \citep[e.g.,][]{Bond2026}.

Here we present the first dedicated study of these three nebulae,
combining very deep H$\alpha$ and [\ion{O}{3}] imaging,
confirmation in the NSNS survey data, and an analysis of the central
stars based on Gaia~DR3, GALEX, and WISE data. Our observations are
described in \S2. In \S3 we characterize each nebula and its central
star, and apply the classification criteria above. Two of the three
objects emerge as apparent evolved PNe, while the third is
probably not a PN on astrometric grounds, but rather ionized interstellar
gas. \S3.5 summarizes our results.

\section{Observations}

\subsection{Deep Narrowband Imaging}

Deep images of the Perseus and Draco fields were obtained by one of us
(Y.S.) with a Takahashi FSQ-106 f/5 apochromatic astrograph (530~mm
focal length) at the Oukaimeden Observatory, Morocco, equipped with a
Player One Zeus Pro~M CMOS camera (IMX455 sensor, $9576 \times 6388$
pixels of 3.76~$\mu$m), yielding an image scale of
$1.46^{\prime\prime}$~pix$^{-1}$ and a $3.9\degree \times 2.6\degree$ field of
view. Narrowband images were taken through Astronomik MaxFR 6~nm
H$\alpha$ and [\ion{O}{3}] $\lambda$5007 filters. The Draco field was
observed between 2026 June 6 and July 10, with total exposure times of
34.8~hr ($139 \times 900$~s) in H$\alpha$ and 55.8~hr
($223 \times 900$~s) in [\ion{O}{3}]. The Perseus field was observed
from 2026 September onward, with total exposure times of 27.5~hr
($110 \times 900$~s) in H$\alpha$ and 21.2~hr ($85 \times 900$~s) in
[\ion{O}{3}].
Broadband LRGB images were also obtained.

The Cepheus field was observed by one of us (J.D.W.) with two
instruments, namely a Takahashi FSQ-85EDX f/5.3 refractor (450~mm focal
length) at the Oukaimeden Observatory, Morocco, equipped with a
Player One Zeus CMOS camera (IMX455 sensor, $1.72^{\prime\prime}$~pix$^{-1}$)
and Optolong 3~nm H$\alpha$ and [\ion{O}{3}] filters, and an Askar
FRA600 f/5.6 astrograph (600~mm focal length) in Texas, USA, equipped
with a ZWO ASI2600MM Pro camera ($1.29^{\prime\prime}$~pix$^{-1}$) and ZWO 7~nm
filters. The total integration times are 29.0~hr in H$\alpha$ and 70.6~hr in [\ion{O}{3}]. The data were acquired between 2026 June 6 and July 15, using 900~s subexposures in Morocco and 1200~s subexposures in Texas.

All data were reduced and processed using PixInsight and Photoshop,
and the astrometric calibration of the processed images was verified
against Gaia~DR3 star positions.

\subsection{MDM Observatory Photometry}

Johnson $UBV$ images of the three central-star fields were obtained
with the MDM Observatory 2.4~m Hiltner telescope and OSMOS
($0.54^{\prime\prime}$~pix$^{-1}$), with 30~s exposures in each band for the
Cepheus and Draco fields on 2026 November 12 (UT), and 60~s
exposures for the Perseus field on 2026 October 9 (UT). The frames
were bias-subtracted, flat-fielded, cropped, and cleaned of cosmic
rays. Zero points were derived in each target field from Gaia DR3
synthetic photometry standards \citep[GSPC;][]{Montegriffo2023},
which are themselves standardized on the Landolt system. For the
November 12 fields, this calibration was cross-checked against
Landolt standards in SA~110 and SA~111 \citep{Landolt1992} observed
the same night, the two routes agreeing to 0.01--0.06~mag. The
quoted $U-B$ uncertainties are dominated by the extrapolation of
the $U$ color term to colors bluer than any field calibrator.

\subsection{Survey and Archival Data}

Independent confirmation of these three nebulae was done using the Northern Sky Narrowband
Survey (NSNS) DR0.2 [\ion{O}{3}], H$\alpha$, [\ion{S}{2}] and continuum
images \citep{Ziegenbalg2025}. We did not obtain [\ion{S}{2}] images of our own, so we cannot
assess the [\ion{S}{2}] emission of these nebulae.
For the stellar analysis we used the white dwarf catalog of
\citet{GentileFusillo2021}, the hot subdwarf catalog of
\citet{Culpan2022}, the geometric distance estimates of
\citet{BailerJones2021}, GALEX ultraviolet photometry where available,
and AllWISE infrared data.
Stellar astrometry quoted below has been updated to Gaia~DR4
\citep{GaiaDR4}, released while this paper was in preparation. None
of the three stars has a non-single-star solution in DR4.

\section{Results and Discussion}

\subsection{Sai~4: the Perseus nebula}

\begin{figure*}
\centering
\includegraphics[angle=0,width=12.0cm]{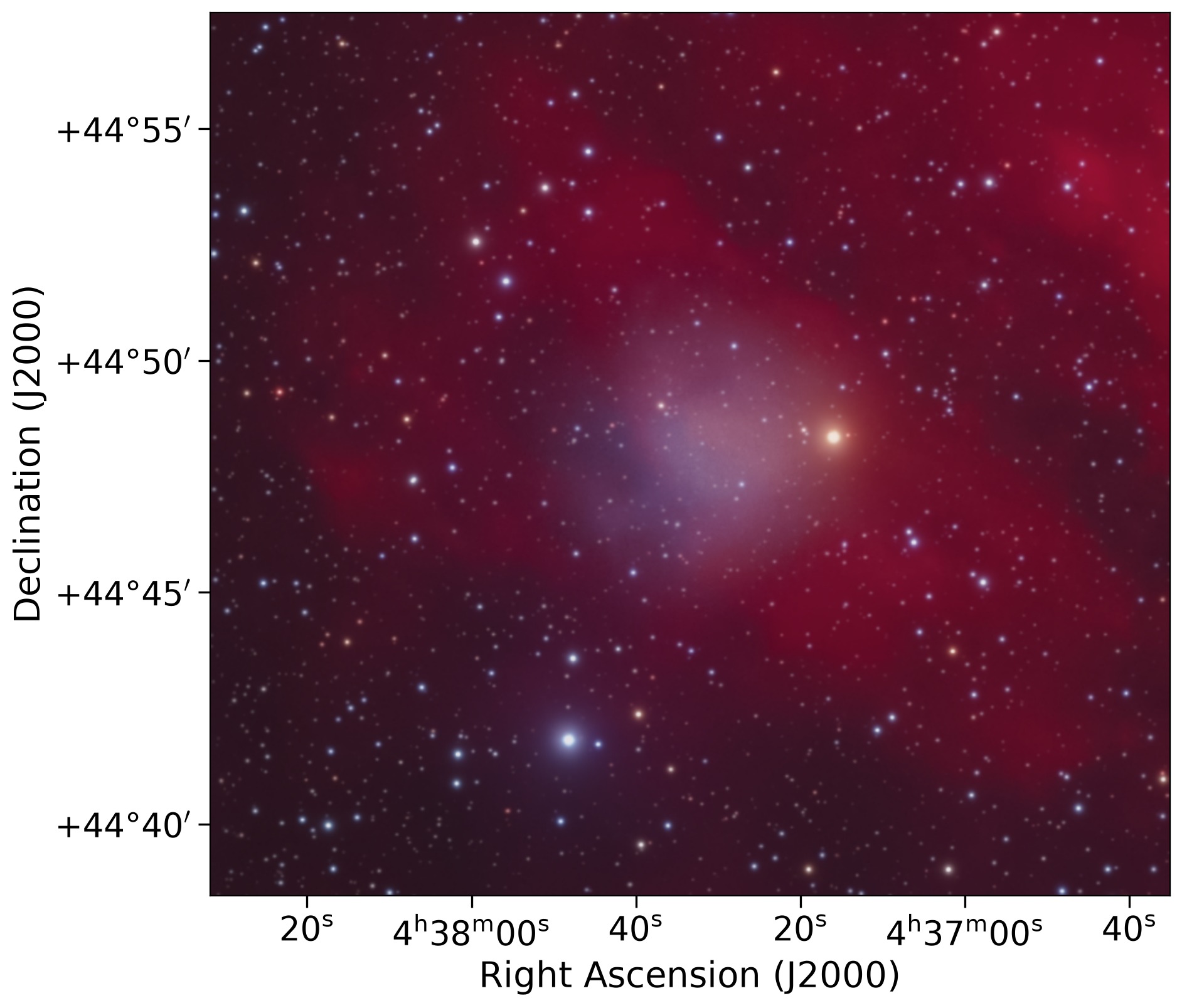}\\[6pt]
\includegraphics[angle=0,width=15.0cm]{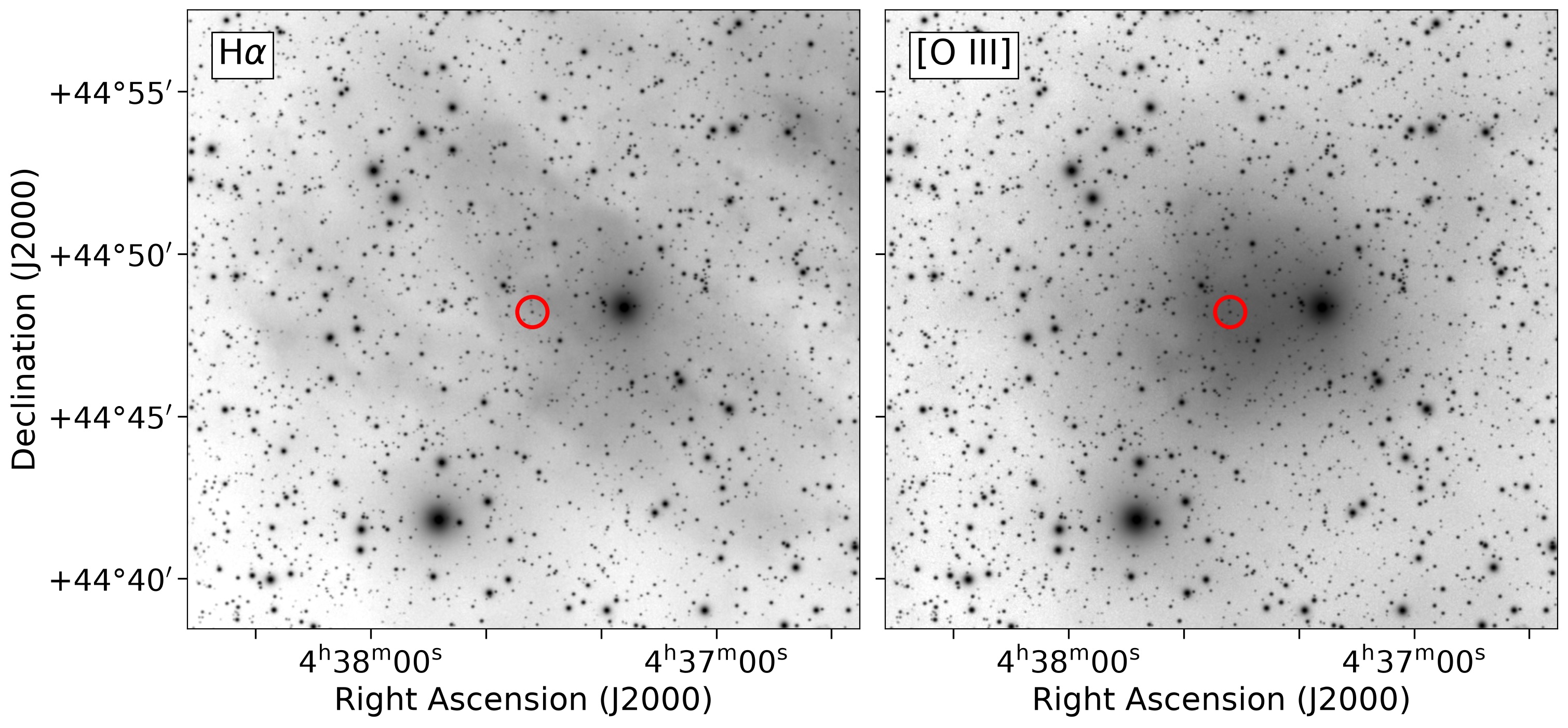}\\[6pt]
\includegraphics[angle=0,width=15.0cm]{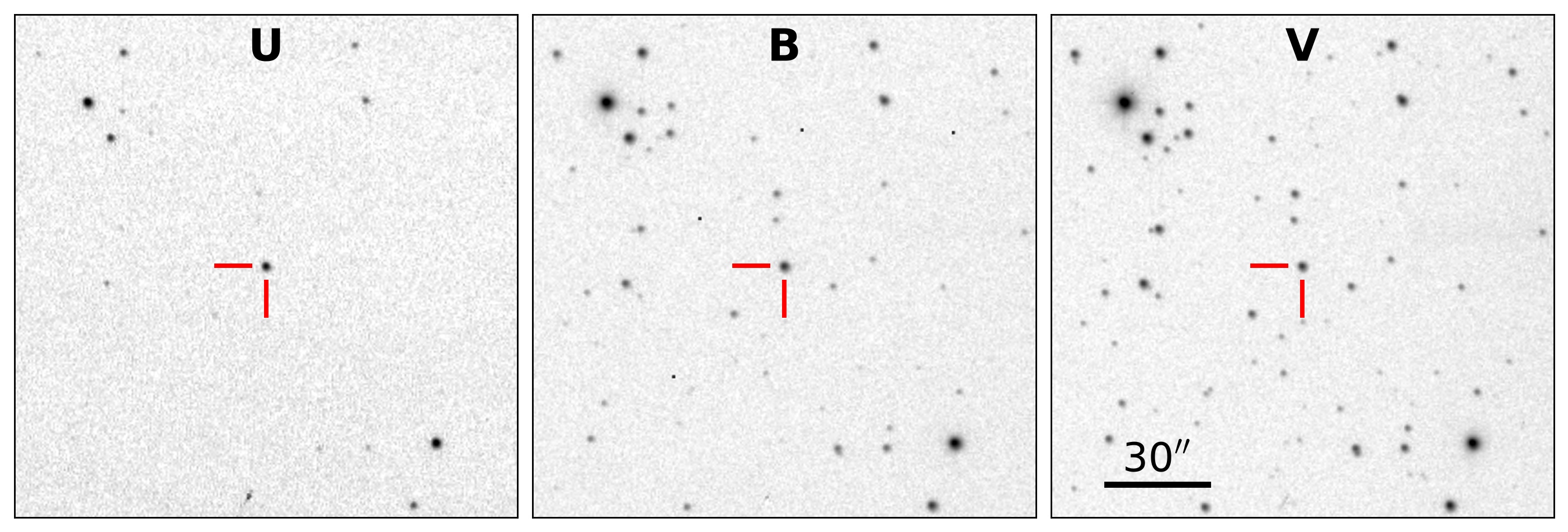}
\caption{Top: Deep narrowband color composite (H$\alpha$ and [\ion{O}{3}]) of Sai~4 (the Perseus nebula). Middle: the same field in H$\alpha$ (left) and [\ion{O}{3}] (right), shown as negatives. The red circle marks the central star. Bottom: MDM 2.4~m $U$ (left), $B$ (middle), and $V$ (right) images of the central star, indicated by the tick marks. Each panel is $150'' \times 150''$, north up, east to the left.}
\label{FigPerImg}
\end{figure*}

Our images reveal a  [\ion{O}{3}]-dominated nebula of 6$'$
diameter centered at $\alpha$(J2000) = 4$^{\rm h}$37$^{\rm m}$32$^{\rm s}$,
$\delta$(J2000) = +44$\degree$48$'$ ($l = 159.2\degree$,
$b = -1.5\degree$), embedded in a much fainter, elongated [\ion{O}{3}]
halo of $\sim$22$'$ $\times$ 17$'$ (Fig.~\ref{FigPerImg}). In NSNS images, the [\ion{O}{3}] emission is strong, whereas H$\alpha$ is weak. The emission is
azimuthally symmetric about the central star.
No extended NVSS \citep{Condon1998} radio emission is associated with the
nebula. The only NVSS source within it is compact (61~mJy, 1.4$'$ from the
central star) and has a steep spectrum (spectral index of $\approx -0.9$
between 327~MHz and 1.4~GHz, using WENSS; \citealt{Rengelink1997}), as
expected for an unrelated background source. The regular morphology
and lack of associated radio emission argue against a
supernova remnant. A marginal ($\sim$3$\sigma$) WISE 22~$\mu$m excess is seen
within $\sim$6$''$ of the central star, but it is not listed in the AllWISE
catalog. If confirmed, it would suggest warm circumstellar dust.

Near the geometric center of the nebula (within $\sim$20$''$) lies a
hot white dwarf, Gaia~DR3 253119465183909760
($G = 17.5$, BP$-$RP $= +0.03$), listed by \citet{GentileFusillo2021}
with a white dwarf probability of 0.84 and a photometric
$T_{\rm eff} \approx 81$~kK (pure-H atmosphere solution).
Low-resolution Gaia XP spectra suggest an uncertain DB-type
classification \citep{Vincent2024}. Its Gaia~DR4 parallax
($1.575 \pm 0.069$~mas) places it at $635 \pm 28$~pc. The mean extinction toward the star
($A_V \approx 1.3$; \citealt{GentileFusillo2021}) is consistent with the
star's moderately blue observed color.
MDM $UBV$ photometry (\S2.2) gives $V = 17.62 \pm 0.02$,
$B-V = -0.02 \pm 0.05$, and $U-B = -1.25 \pm 0.34$ for the star.
Once this extinction is accounted for, the dereddened colors would
be those of a very hot star, independently supporting the hot white
dwarf classification.

At 630~pc the 6$'$ nebula is 1.1~pc across, squarely within the size
range of evolved PNe, and the implied kinematic age for an expansion
velocity of 25~km~s$^{-1}$ is $\sim$22~kyr (9--45~kyr for
12--60~km~s$^{-1}$). The cooling age of the star is not yet
constrained, since the uncertainty on its photometric temperature is
large ($\approx$44~kK). An 81~kK white dwarf comfortably accounts for the
[\ion{O}{3}]-dominated excitation. With a nebula centered on a
hot subluminous star, PN-like excitation, a physical size in the PN
range, and a short kinematic age, Sai~4 satisfies
every imaging-based criterion of \S1. It is an apparent evolved PN,
with spectroscopic confirmation (line ratios and expansion) as the
remaining step.

\subsection{ZieSaiDW~1: the Cepheus nebula}

\begin{figure*}
\centering
\includegraphics[angle=0,width=11.0cm]{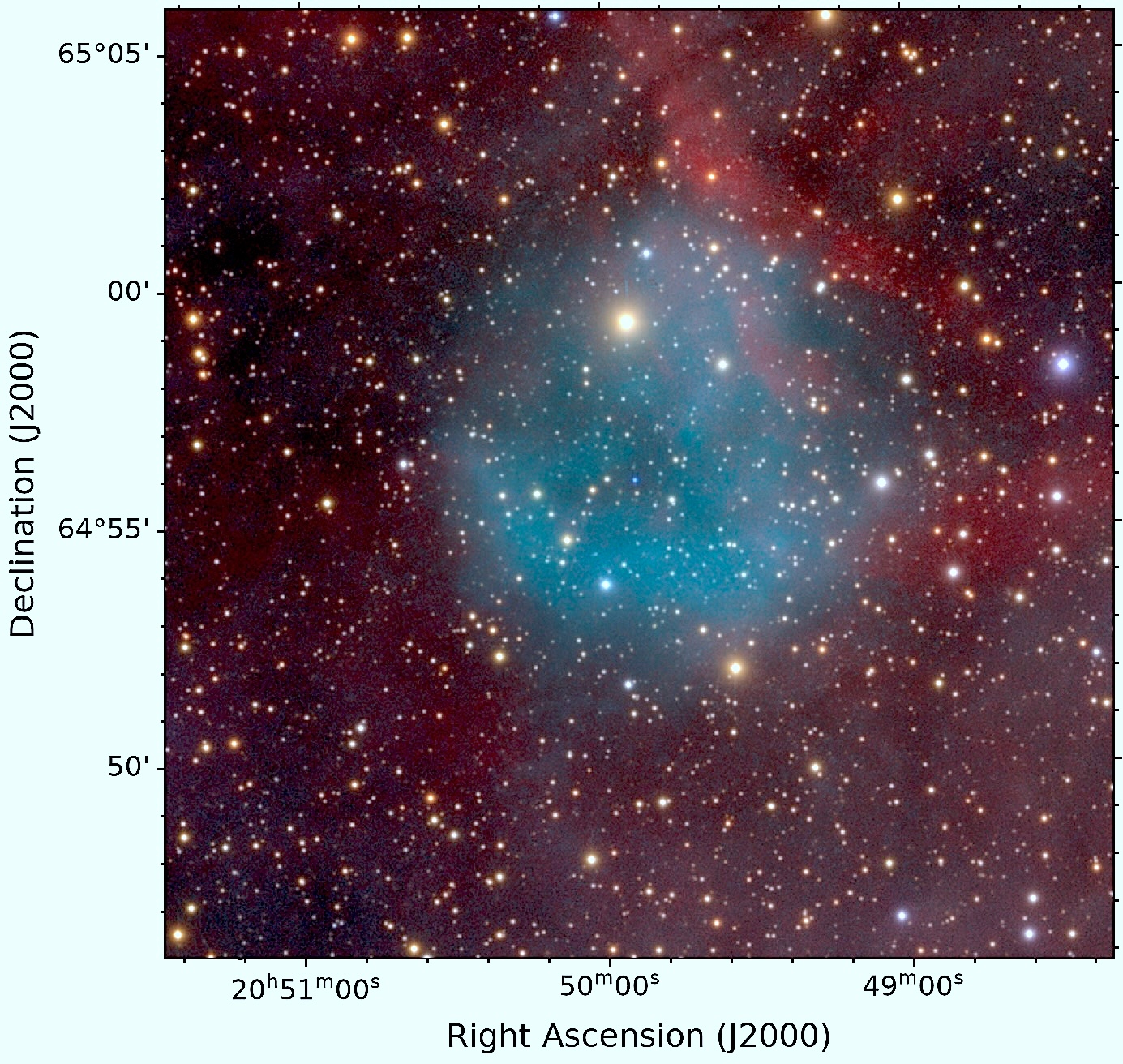}\\[6pt]
\includegraphics[angle=0,width=15.0cm]{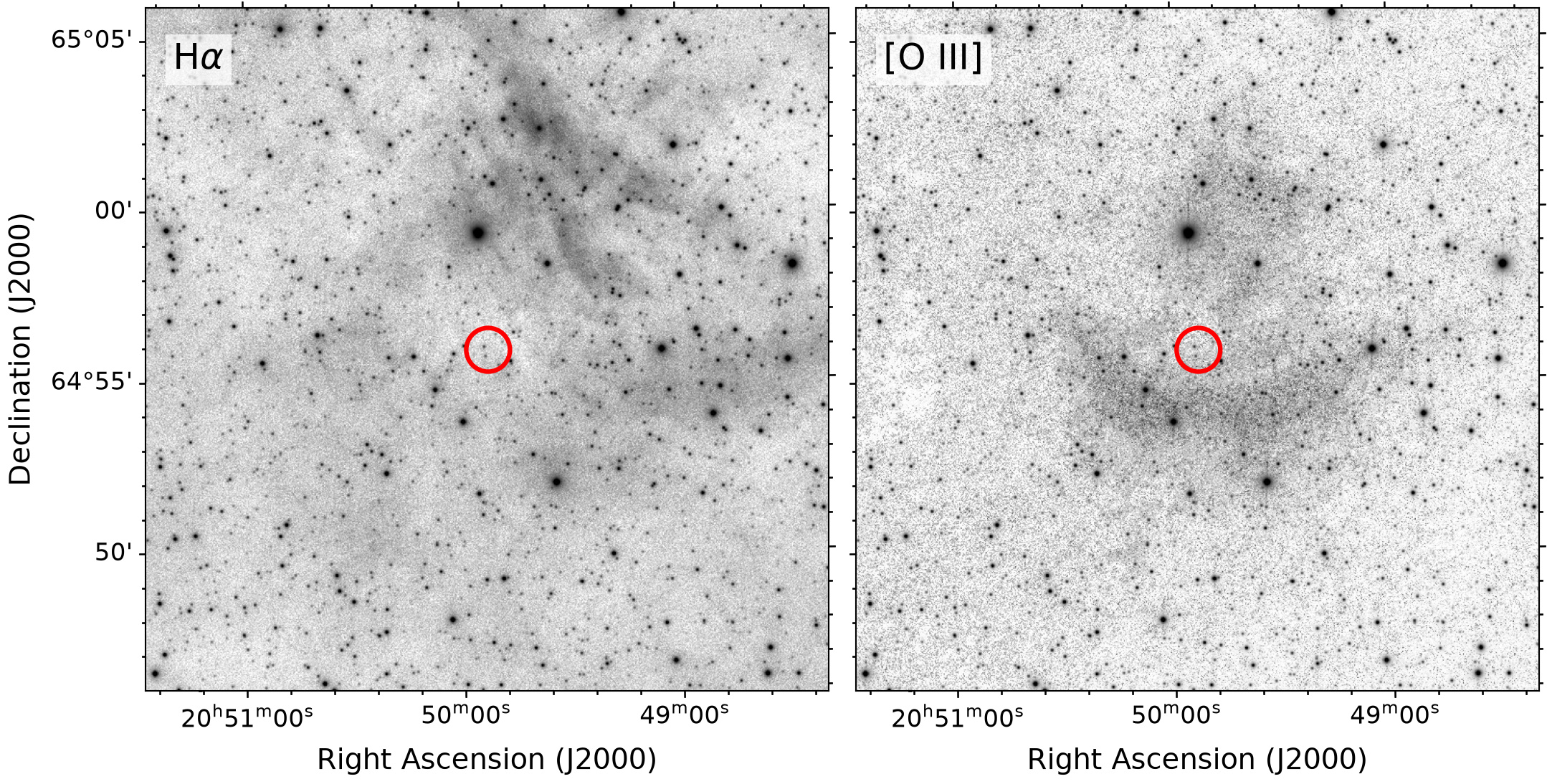}\\[6pt]
\includegraphics[angle=0,width=13.5cm]{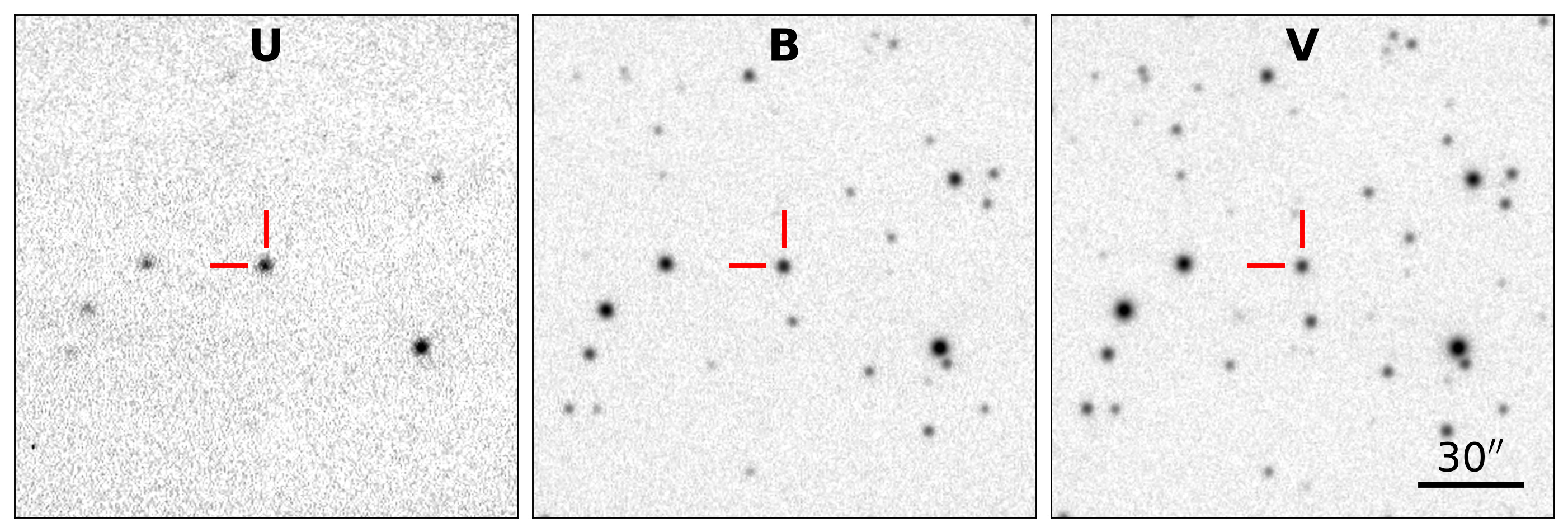}
\caption{Top: Deep color composite of ZieSaiDW~1 (the Cepheus nebula). Middle: H$\alpha$ (left) and [\ion{O}{3}] (right) negatives. The red circle marks the central star. Bottom: MDM 2.4~m $U$ (left), $B$ (middle), and $V$ (right) images of the central star, indicated by the tick marks. Each panel is $150'' \times 150''$, north up, east to the left.}
\label{FigCepImg}
\end{figure*}

The Cepheus nebula is a well-defined, high-excitation [\ion{O}{3}]
nebula of 10$'$ diameter centered at
$\alpha$(J2000) = 20$^{\rm h}$49$^{\rm m}$53$^{\rm s}$,
$\delta$(J2000) = +64$\degree$55$'$54$''$ ($l = 100.7\degree$,
$b = +13.1\degree$), lying within a fainter diffuse [\ion{O}{3}]
region of $\sim$37$'$ noted in the NSNS catalog (Fig.~\ref{FigCepImg}). In NSNS images, the
nebula shows [\ion{O}{3}] emission and only weak H$\alpha$.
[\ion{S}{2}] emission is noted in the NSNS catalog for this region,
and its relation to the nebula remains to be established.

\begin{figure}
\centering
\includegraphics[angle=0,width=8.8cm]{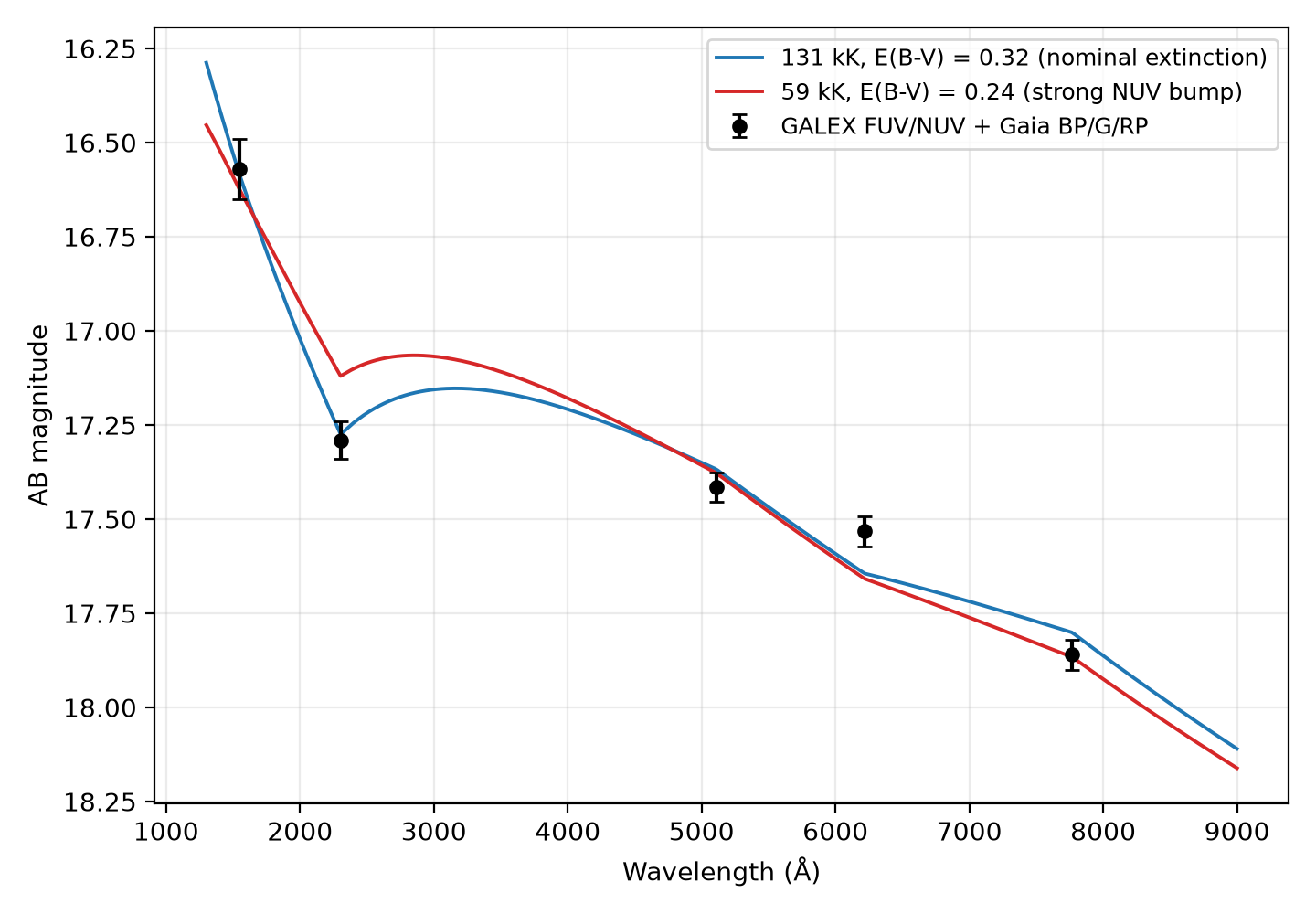}
\caption{Spectral energy distribution of the central star of ZieSaiDW~1
(GALEX FUV/NUV and Gaia BP/$G$/RP) with blackbody plus extinction
fits. Both acceptable families of solutions require a hot
($\gtrsim$60~kK), compact ($R \approx 0.02$--0.035~R$_{\odot}$)
star.}
\label{FigCepSed}
\end{figure}

At the center of the nebula lies Gaia~DR3 2197568743407319552
($G = 17.4$, BP$-$RP $= -0.12$, RUWE $= 0.93$), listed as a white
dwarf in the Gaia DR2 and EDR3 white dwarf catalogs, with a solid
Gaia~DR4 parallax ($0.959 \pm 0.046$~mas, $d = 1040 \pm 50$~pc). The star is
UV-bright in GALEX (FUV $= 16.57$, NUV $= 17.29$,
FUV$-$NUV $= -0.72$). We fitted its five-band spectral energy
distribution (GALEX FUV/NUV + Gaia BP/$G$/RP) with a blackbody plus
extinction (Fig.~\ref{FigCepSed}). All acceptable solutions require a
hot, compact star. Best-fit temperatures range from $\sim$60~kK to
$\sim$130~kK depending on the adopted ultraviolet extinction law,
with $E(B-V) \approx 0.2$--0.3 and an implied radius of
0.02--0.035~R$_{\odot}$ at 1~kpc, i.e.\ a hot white dwarf or compact
pre-white dwarf. The derived reddening also explains the star's
moderate optical color. A precise temperature will require
spectroscopy, but the SED alone establishes a source hot enough to
power the [\ion{O}{3}]-dominated nebula.
MDM $UBV$ photometry (\S2.2) gives $V = 17.48 \pm 0.02$,
$B-V = -0.09 \pm 0.06$, and $U-B = -0.90 \pm 0.24$. With the
$E(B-V) \approx 0.2$--0.3 of the SED fit, the dereddened colors
($(B-V)_0 \approx -0.3$, $(U-B)_0 \approx -1.1$) independently
require a very hot star. Gaia DR4 additionally flags the star as a
low-amplitude photometric variable ($G$ range 0.054~mag,
$\sigma = 0.015$~mag over 87 field-of-view transits), unclassified by
the DR4 variability pipeline. Low-level variability is common among
central stars of PNe and motivates time-series follow-up.

At 1.0~kpc the 10$'$ nebula is $\sim$3~pc across, at the upper end of
the known PN size distribution, and the implied kinematic age is of
order 50--75~kyr. If confirmed, ZieSaiDW~1 would be among the largest and
most evolved PNe known. As for Sai~4, every imaging-based criterion
is satisfied, and we classify the nebula as an apparent, very evolved
PN pending spectroscopy. The alternative, a Str\"omgren zone in
ambient gas, cannot be fully excluded without line ratios, but the
sharp rim of the nebula and its symmetry about the star favor an
ejected origin.

\subsection{The HS~1830+7209 nebula (Draco): probably not a PN}

\begin{figure*}
\centering
\includegraphics[angle=0,width=11.0cm]{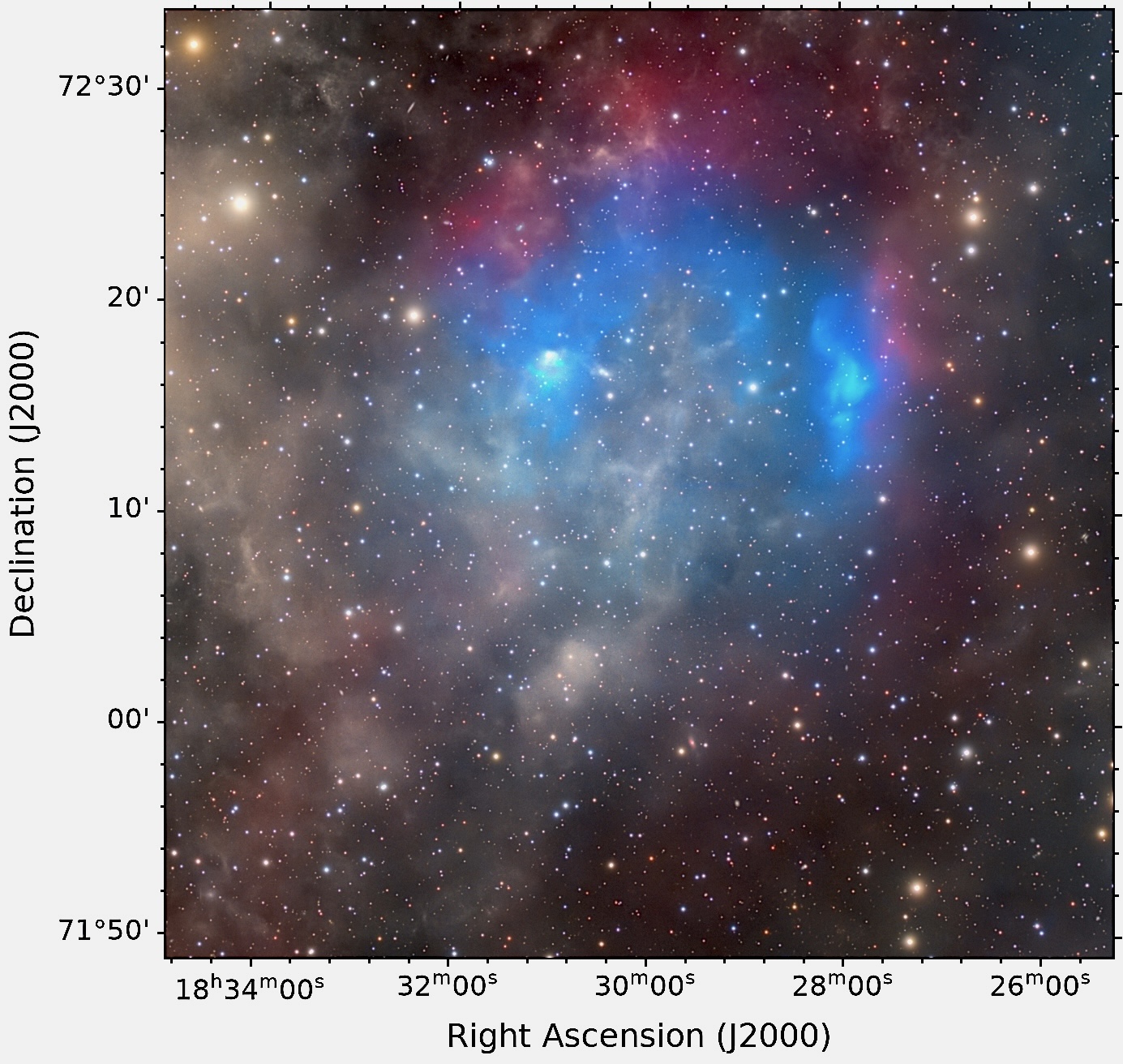}\\[6pt]
\includegraphics[angle=0,width=15.0cm]{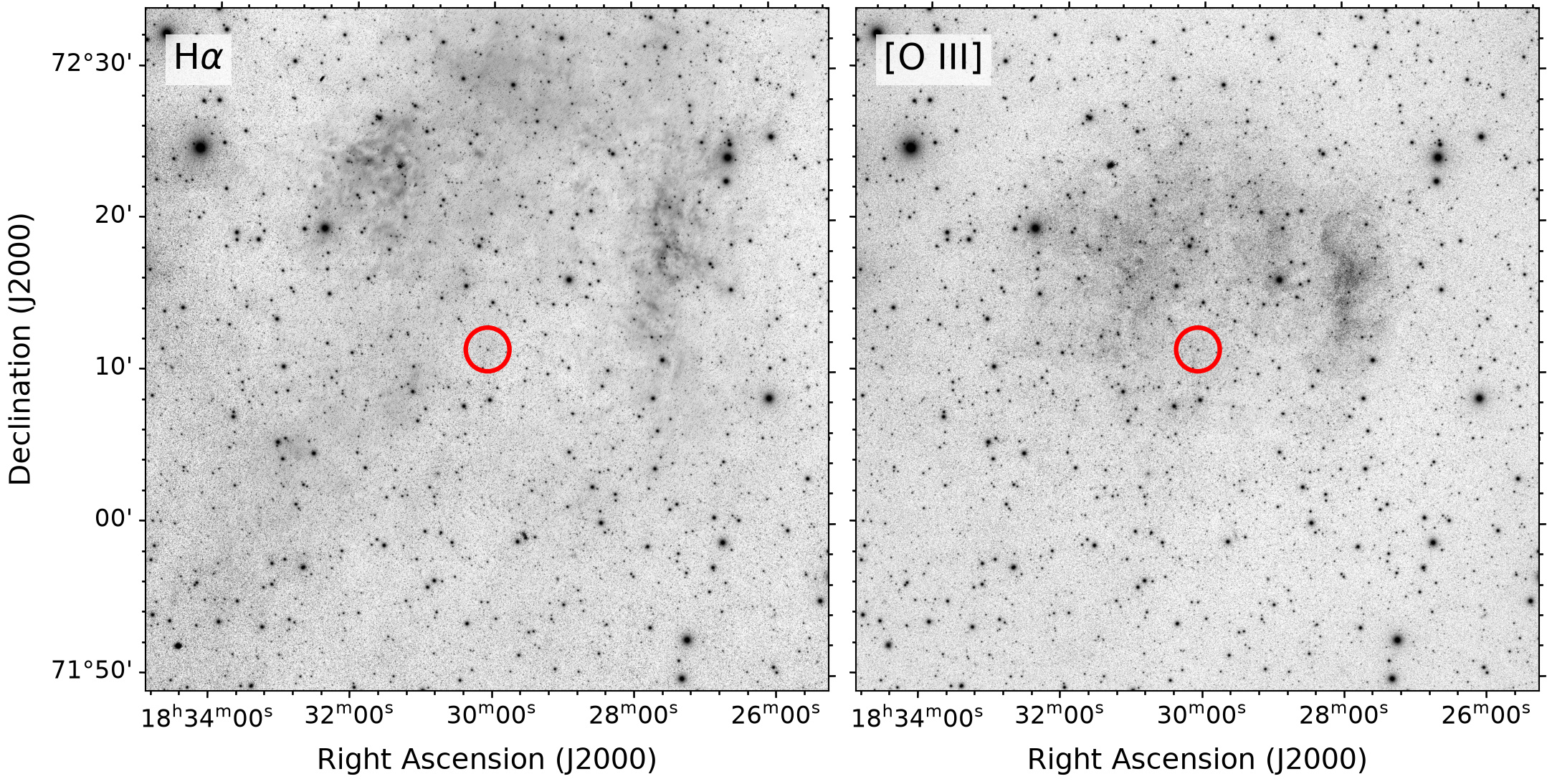}\\[6pt]
\includegraphics[angle=0,width=13.5cm]{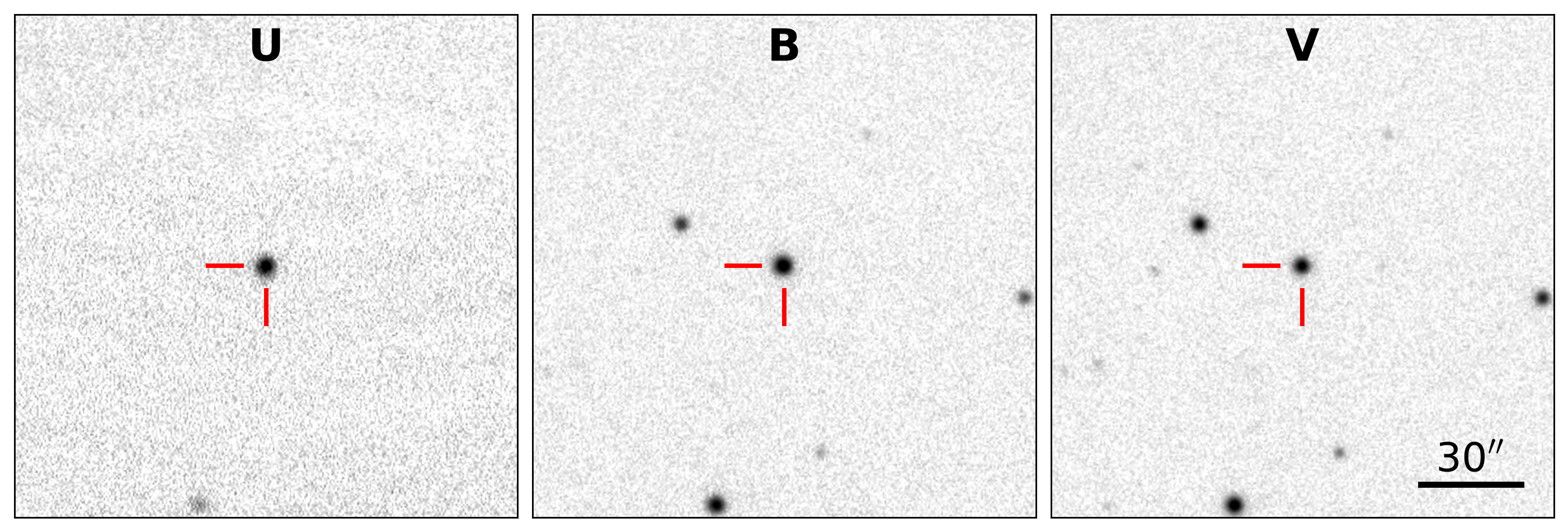}
\caption{Top: Deep color composite of the HS~1830+7209 nebula in Draco. Middle: H$\alpha$ (left) and [\ion{O}{3}] (right) negatives. The red circle marks the DO star. Bottom: MDM 2.4~m $U$ (left), $B$ (middle), and $V$ (right) images of the DO star, indicated by the tick marks. Each panel is $150'' \times 150''$, north up, east to the left.}
\label{FigDraImg}
\end{figure*}

The Draco nebula would, at first glance, appear the most promising PN
field of the three. It shows a $\sim$22$'$ [\ion{O}{3}]-dominated nebula with a
faint H$\alpha$ rim, around a catalogued hot
star, the DO-type star HS~1830+7209 \citep{DreizlerWerner1996} (Fig.~\ref{FigDraImg}). The NSNS data show the same picture at low
resolution, namely [\ion{O}{3}] emission
with no significant H$\alpha$ emission.

Gaia astrometry, however, argues strongly against the PN interpretation. The star's
Gaia~DR4 parallax ($0.2644 \pm 0.0280$~mas, with a clean astrometric
solution, RUWE $= 0.91$ and zero excess noise) corresponds to a
distance of 3.8~kpc (3.4--4.2~kpc), placing it $\approx$1.7~kpc
above the Galactic plane with a heliocentric transverse velocity of
$\approx$117~km~s$^{-1}$.
At that distance the 22$'$ nebula would be 22--27~pc across, an order
of magnitude larger than any confirmed PN. For the nebula to be a PN
($\leq$3~pc), the star would need a parallax $\geq$2.1~mas, excluded
at $\approx$66$\sigma$. The spectroscopic parameters of the star
($T_{\rm eff} = 100$~kK, $\log g = 7.2$; \citealt{DreizlerWerner1996}) would
imply a smaller distance of about 1~kpc, but the corresponding parallax
of $\sim$1~mas is excluded at more than 20$\sigma$ by Gaia, and we adopt
the Gaia distance. At this distance, its absolute magnitude ($M_G \approx +3.7$) is far too
luminous for a white dwarf on the cooling sequence and corresponds to
a luminous DO pre-white dwarf \citep[flagged as a hot subluminous
candidate by][]{Culpan2022}.
MDM $UBV$ photometry (\S2.2) gives $V = 16.61 \pm 0.01$,
$B-V = -0.29 \pm 0.06$, and $U-B = -1.03 \pm 0.32$. The reddening
at this latitude is small, so these are essentially the intrinsic
colors of a very hot star, as expected for the DO classification.
Gaia DR4 also flags HS~1830+7209 as a low-amplitude photometric
variable ($G$ range 0.031~mag, $\sigma = 6.4$~mmag over 72 transits),
which its variability classifier associates with the hot-subdwarf
pulsator class ($p = 0.9996$), the closest available template for
pulsations of a hot compact evolved star, further supporting the DO
nature.

We searched for alternative ionizing sources that could rescue a PN
interpretation at a smaller distance. HS~1830+7209 is the only blue
source (BP$-$RP $< 0.3$) brighter than $G = 20$ within 8$'$ of the nebula's center. A faint
white dwarf missed by color-based selections does exist in the field
(Gaia DR3 2265863636852025216, $G = 19.7$ at 298~pc, 3.4$'$ from the DO star), but its absolute magnitude ($M_G = 12.3$) implies
$T_{\rm eff} \approx 10$~kK, far too cool to ionize anything. Several
solar-color stars with elevated RUWE lie 3--4$'$ from the DO star at
400--480~pc, where the nebula would have a PN-compatible size, and an
Abell~35-like hidden hot companion around one of them has to be
considered. The one closest to the middle of the [\ion{O}{3}] emission
(Gaia DR3 2265871092916961024, at 459~pc) is detected by GALEX in the
NUV (19.9~mag) but not in the FUV, although nearby sources are detected
down to FUV $\approx 21.8$, which argues against a hot companion. The two others,
south of the DO star, are outside the GALEX coverage, and a hidden companion
cannot be fully excluded for them. In contrast, the DO star
is itself a strong ultraviolet source (FUV $= 14.57$, NUV $= 15.29$) and
lies within $\sim$3$'$ of the center of the faint outer [\ion{O}{3}]
envelope in the NSNS data, the brighter emission being displaced to
the north.

The most natural interpretation is therefore that the Draco nebula is
probably ambient interstellar gas photoionized in situ by the DO
star, i.e., a Str\"omgren zone in the low-density gas $\sim$1.7~kpc above
the plane, a smaller analog of the giant ionized nebulosity around
PG~1034+001 \citep{Hewett2003, Rauch2004}. Only a handful of such
nebulae are known, and each provides a rare probe of both the
ionizing output of the star and the density of the halo gas it
traverses. A Str\"omgren radius of this size is energetically
plausible at such heights above the plane, where ambient densities of
order 0.01~cm$^{-3}$ or less are expected ($R_S \propto n^{-2/3}$).
Two further observations support ionized ambient gas over an ejected
or swept-up shell. First, the H$\alpha$ rim is brightest on the northwestern
side, yet this asymmetry axis lies roughly perpendicular
($\sim$85$\degree$) to the star's direction of motion relative to
the local gas, corrected for Galactic rotation, as expected
from an ambient density gradient rather than from a bow shock or
trailing wake. Second, sector photometry of the NSNS data reveals no trailing
emission along the anti-motion direction (all sectors of a
12$'$--25$'$ annulus lie within $\pm$0.3$\sigma$ of the mean
background). As a post-AGB star, HS~1830+7209 probably once had a true
PN, long since dissipated. The nebula we see today would then be its radiation
lighting up gas that it does not own.

\subsection{Comparison and classification}

Table~\ref{TabStars} summarizes the central stars and
the nebulae. The same set of imaging-based
criteria (\S1) classifies the three objects differently. Sai~4 and
ZieSaiDW~1 satisfy all of them ([\ion{O}{3}] nebula centered on a
hot compact star, high excitation, physical size and age
in the PN range) and are apparent evolved PNe, while the HS~1830+7209 nebula fails
the size criterion if it lies at the distance of the DO star, and is probably ionized ambient gas.
We note that this outcome, two objects promoted and one probably excluded by the same method, is itself a useful check that the classification is
driven by the data rather than by expectation.

\begin{table*}
\caption{Central stars and nebulae. Astrometry is from Gaia DR4 and $UBV$
photometry from MDM (\S2.2).}
\label{TabStars}
\centering
\begin{tabular}{lccc}
\hline\hline
 & Sai 4 (Per) & ZieSaiDW 1 (Cep) & HS 1830+7209 (Dra) \\
\hline
Star & Gaia DR3 253119465183909760 & Gaia DR3 2197568743407319552 & HS 1830+7209 \\
$\alpha$, $\delta$ (J2000) & 04:37:31.9 +44:48:12 & 20:49:52.8 +64:55:53 & 18:30:04.7 +72:11:36 \\
$G$ (mag) & 17.5 & 17.4 & 16.5 \\
BP$-$RP (mag) & $+0.03$ & $-0.12$ & $-0.48$ \\
$V$ (mag) & $17.62 \pm 0.02$ & $17.48 \pm 0.02$ & $16.61 \pm 0.01$ \\
$B-V$ (mag) & $-0.02 \pm 0.05$ & $-0.09 \pm 0.06$ & $-0.29 \pm 0.06$ \\
$U-B$ (mag) & $-1.25 \pm 0.34$ & $-0.90 \pm 0.24$ & $-1.03 \pm 0.32$ \\
Parallax (mas) & $1.575 \pm 0.069$ & $0.959 \pm 0.046$ & $0.264 \pm 0.028$ \\
Distance (pc) & $635 \pm 28$ & $1040 \pm 50$ & $3780 \pm 400$ \\
Nature & hot WD ($\approx$81 kK) & hot compact star (60--130 kK) & luminous DO star \\
\hline
[\ion{O}{3}] angular diameter & 6$'$ & 10$'$ & $\sim$22$'$ \\
Physical diameter (pc) & 1.1 & $\sim$3 & 22--27 \\
Kinematic age (kyr) & $\sim$22 & 50--75 & \nodata \\
Classification & apparent evolved PN & apparent evolved PN & probably ionized ISM \\
\hline
\end{tabular}
\end{table*}

\subsection{Summary}

We have presented the first dedicated study of three large nebulae
first reported in the NSNS survey data. Deep H$\alpha$ and
[\ion{O}{3}] imaging, measurements in the survey data,
and Gaia/GALEX analysis of the central stars lead to the following
conclusions:

(1) Sai~4 in Perseus is a 6$'$ (1.1~pc) [\ion{O}{3}]-dominated
nebula centered on an 81~kK white dwarf at $\approx$630~pc, with a
kinematic age of $\sim$22~kyr. It is an apparent evolved PN and the cleanest case of the three.

(2) ZieSaiDW~1 in Cepheus is a 10$'$ ($\sim$3~pc) high-excitation nebula
centered on a UV-bright hot compact star at $\approx$1~kpc. It is an
apparent, very evolved PN at the upper end of the PN size
distribution.

(3) The HS~1830+7209 nebula in Draco, a 22$'$ nebula around the DO star
HS~1830+7209, is excluded as a PN at $\approx$66$\sigma$ by Gaia
astrometry if the DO star is its central star (22--27~pc at 3.4--4.2~kpc) and is probably ambient halo
gas ionized in situ by the star, an analog of the PG~1034+001
nebulosity.

Low-resolution spectroscopy of the two apparent PNe (line ratios and
expansion velocities) and ultraviolet photometry of the candidate
ionizing stars are the natural next steps, and would complete the
qualification of these objects.
The MDM $UBV$ colors reported in \S3 already provide the
photometric part of this verdict. All three central stars show the
ultraviolet excess of very hot stars.

\begin{acknowledgements}
We would like to thank Stefan Ziegenbalg for conducting the NSNS and
for making its data publicly available, and Pascal Le D\^u for
registering ZieSaiDW~1 and Sai~4.
We thank the Oukaimeden Observatory for hosting the telescopes used for
the Perseus and Draco observations and part of the Cepheus observations.
We gratefully acknowledge the Olympus Mons Astronomy Club of the
University of Mons (UMONS) for providing the opportunity to collect the
observational data that contributed to this work. The Olympus Mons
Astronomy Club also wishes to express its sincere gratitude to the
University of Mons for its support in the acquisition of the telescope
and for its continued commitment to the club's activities.
Based in part on observations obtained at the MDM Observatory,
operated by Dartmouth College, Columbia University, Ohio State
University, Ohio University, and the University of Michigan.
This work has made use of data from the European Space Agency (ESA) mission
{\it Gaia} (\url{https://www.cosmos.esa.int/gaia}), processed by the {\it Gaia}
Data Processing and Analysis Consortium (DPAC,
\url{https://www.cosmos.esa.int/web/gaia/dpac/consortium}). Funding for the DPAC
has been provided by national institutions, in particular the institutions
participating in the {\it Gaia} Multilateral Agreement.
This research has made use of the SIMBAD database and the VizieR
catalogue access tool, CDS, Strasbourg, France.
This publication makes use of data products from the Wide-field Infrared
Survey Explorer, which is a joint project of the University of California,
Los Angeles, and the Jet Propulsion Laboratory/California Institute of
Technology, funded by the National Aeronautics and Space Administration.
The National Radio Astronomy Observatory is a facility of the National
Science Foundation operated under cooperative agreement by Associated
Universities, Inc.
This work makes use of data from the NASA Galaxy Evolution Explorer
(GALEX).
\end{acknowledgements}

AI-based tools (Anthropic's
Claude) were used to assist with the data analysis and the preparation
of this manuscript, with all results and text verified by the authors.

\facilities{MDM Observatory (2.4m Hiltner)}
\software{PixInsight, Photoshop}

\bibliographystyle{aa}
\bibliography{pirate}

\end{document}